# Switching probability of perpendicular magnetization driven by spin-orbit torque at zero applied magnetic field

Yingqian Xu[1], Tianyi Zhang[1], Caihua Wan[1]*, Xiufeng Han[1,2,3]*

[1]Beijing National Laboratory for Condensed Matter Physics, Institute of Physics, University of Chinese Academy of Sciences, Chinese Academy of Sciences, Beijing 100190, China

[2]Center of Materials Science and Optoelectronics Engineering, University of Chinese Academy of Sciences, Beijing 100049, China

[3]Songshan Lake Materials Laboratory, Dongguan, Guangdong 523808, China

Corresponding authors: xfhan@iphy.ac.cn; wancaihua@iphy.ac.cn.

## Abstract:

Probabilistic switching of perpendicular magnetization driven by spin-orbit torque (SOT) has shown considerable potential for true/physical random number generation, probabilistic computing, stochastic computing, and information security. While most application-oriented studies have focused on the saturation regime with a switching probability of approximately 50%, the dynamical origin of the transition from zero to 50% switching probability remains insufficiently understood. Here, through macrospin simulations and theoretical analysis, we reveal that this probability transition originates from the dynamical evolution of thermally distributed initial magnetization states toward different current-driven stable states. The boundary is determined by the stable manifold of a saddle point. In the weak-damping limit, a conserved quantity of the magnetization dynamics enables an analytical determination of the critical initial magnetization state. By incorporating the thermal equilibrium distribution of the initial magnetization, we establish an analytical model for the current-density dependence of the switching probability. The model agrees well with numerical simulations in the weak-damping regime. Furthermore, numerical simulations indicate that thermal fluctuations during the current pulse have a minor influence on the probability transition under the conditions investigated. These findings offer mechanistic insights into the dynamics of probabilistic SOT-induced switching and establish a theoretical framework for modulating the switching probability in perpendicularly magnetized systems.

## Introduction:

Spin-orbit torque (SOT)[1-3] has emerged as a promising mechanism for data writing in magnetic random-access memory (MRAM) owing to its potential for high-speed operation and high endurance[4, 5]. In particular, SOT-driven magnetic tunnel junctions (SOT-MTJs) with perpendicular magnetic anisotropy (PMA) are attractive for high-density memory applications because of their favorable scalability and thermal stability[4]. In the conventional type-z configuration[6], where the magnetic easy axis is perpendicular to the film plane, SOT generated by an in-plane polarized spin current cannot deterministically switch the magnetization at zero applied magnetic field owing to the conserved symmetry between the two perpendicular magnetization states. Considerable efforts have therefore been devoted to developing various symmetry-breaking strategies to achieve field-free deterministic switching[7-10].

The same symmetry that hinders deterministic switching can, however, be exploited for physical random number generation. When a current pulse of sufficient amplitude and duration is applied, the magnetization is driven toward an in-plane intermediate state. Upon current removal, thermal fluctuations cause the magnetization to relax toward either of the two perpendicular orientations with equal probability[11]. This intrinsic stochasticity provides a physical source of randomness for true random number generators (TRNG)[12-14] and hardware security applications[15]. For applications in probabilistic computing[16-19], continuous control over the switching probability is also desirable. Previous studies have demonstrated that the switching probability can be continuously tuned from 0% to 100% either by varying the current density under a fixed nonzero external magnetic field or by varying the external magnetic field at a fixed current density[20, 21].

However, the requirement for an external magnetic field complicates device integration and limits scalability. Notably, the switching probability of conventional type-z SOT devices can also be tuned by varying the current density alone in the absence of an external magnetic field. Both experiments and numerical simulations have shown that, for a given initial magnetization polarity and pulse duration, the switching probability $P_{\mathrm{sw}}$ gradually increases from zero to 50% with increasing current density $J$, forming a distinct probability transition region[12, 21-23]. The probability ranges from 50% to 100% can be easily generalized by mirroring the definition of the 1/0 states. Thus, this transition offers a potential route toward field-free, current-tunable probabilistic devices. While the symmetry of the system accounts for the saturation of the switching probability at 50%, the dynamical origin of the transition remains to be fully investigated, preferably analytically.

From a theoretical perspective, previous studies of SOT-induced switching of perpendicular magnetization have largely focused on determining the conditions for magnetization reversal. In the presence of an in-plane magnetic field, analytical expressions for the threshold switching current density have been derived[24]. Thermal activation models have also been developed to describe the field-assisted switching probability[25]. At zero applied magnetic field, previous studies have examined the steady-state solutions of the magnetization dynamics and their stability[26]. However, an analytical model describing the transition in switching probability from 0% to 50%, or equivalently from 100% to 50%, at zero applied magnetic field is still needed.

In this work, we combine macrospin simulations and analytical theory to elucidate the dynamical origin of the switching probability transition at zero applied magnetic field. We show that the stable manifold of a saddle point separates the basins of attraction of a tilted out-of-plane state and an in-plane state. As the current density increases, the displacement of this boundary allows an increasing fraction of the thermally distributed initial magnetization states to evolve toward the in-plane state, giving rise to the gradual increase in switching probability. In the weak-damping limit which is close to practical scenarios, we derive an analytical approximation for the basin boundary using a conserved quantity of the magnetization dynamics. Combining this approximation with the thermal equilibrium distribution of initial magnetization states, we obtain an analytical expression for the current dependence of the switching probability, which coincides with the simulation results. The effects of Gilbert damping and thermal fluctuations during the current pulse are further investigated to assess the applicability of the model. Thus, the model can guide design of TRNG or tunable probabilistic bits based on field-free Z-type SOT-MTJs.

## Model and numerical method:

Figure 1 shows a schematic illustration of the heavy-metal/ferromagnet (HM/FM) bilayer structure considered in this work. The FM free layer is modeled as a circular cylinder with thickness $t_{\mathrm{FM}}$ and diameter $d_{\mathrm{FM}}$, which exhibits perpendicular magnetic anisotropy (PMA). A charge current flowing along the +x direction in the HM layer generates a spin current propagating along the z direction with spin polarization along the y axis, exerting SOT on the magnetization of the FM layer.

Within the macrospin approximation, the total magnetic free energy of the FM layer in the absence of an applied magnetic field is given by

$$E(\theta,\varphi) = -\frac{1}{2} M_s \mu_0 H_k V \cos^2\theta \tag{1}$$

where $M_s$ is the saturation magnetization, $\mu_0 H_k$ is the effective perpendicular anisotropy field including the contribution of the demagnetizing field, $V$ is the volume of the FM layer, $\theta$ and $\varphi$ are the polar and azimuthal angles of the magnetization, respectively.

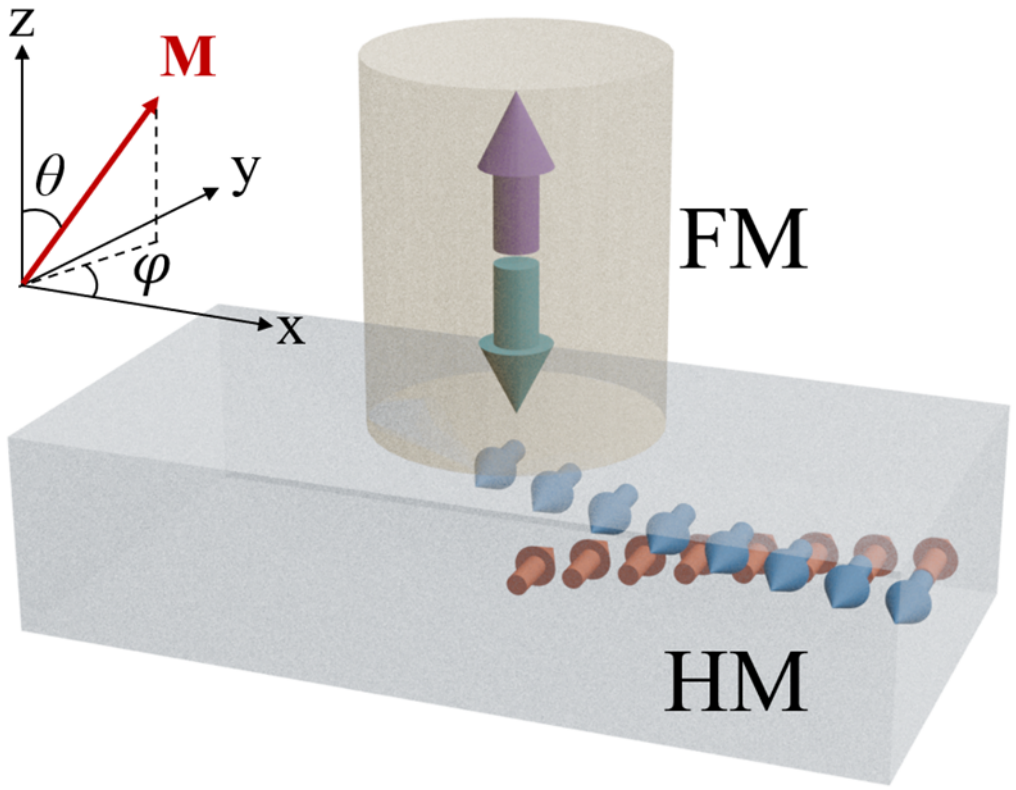

**FIG. 1. Schematic illustration of the model for field-free SOT-induced probabilistic switching of perpendicular magnetization**.

Neglecting the field-like SOT, the magnetization dynamics are described by the Landau-Lifshitz-Gilbert (LLG) equation[27, 28] including the damping-like SOT and a stochastic thermal field

$$\frac{d\overrightarrow{m}}{dt} = -\gamma_0 \overrightarrow{m} \times (\overrightarrow{H}_{eff} + \overrightarrow{H}_{th}) + \alpha \overrightarrow{m} \times \frac{d\overrightarrow{m}}{dt} + \gamma_0 H_{DL} \overrightarrow{m} \times (\overrightarrow{m} \times \overrightarrow{\sigma}) \tag{2}$$

where $\overrightarrow{m} = \overrightarrow{M}/M_s$ is the unit magnetization vector, with $\overrightarrow{M}$ denoting the magnetization vector and $M_s = |\overrightarrow{M}|$ the saturation magnetization. Here, $\gamma_0 = \mu_0\gamma$, where $\gamma$ is the magnitude of the gyromagnetic ratio and $\mu_0$ is the vacuum permeability. The parameter $\alpha$ is the Gilbert damping constant, and $\vec{\sigma} = \vec{e}_y$ defines the reference direction for spin polarization. The sign of the spin polarization relative to this reference direction is incorporated into $H_{\mathrm{DL}}$. The effective anisotropy field, obtained from Eq. (1), is $\overrightarrow{H}_{eff} = H_k m_z \vec{e}_z$, where $m_z = cos\theta$ and $\vec{e}_z$ is the unit vector along the z axis. The effective field associated with the damping-like SOT is given by [29, 30]

$$H_{DL} = \frac{\hbar \xi_{DL} J}{2e\mu_0 M_S t_{FM}} \tag{3}$$

where $\xi_{\mathrm{DL}}$ is the damping-like SOT efficiency, $J$ is the charge current density, $t_{\mathrm{FM}}$ is the effective thickness of the FM layer, $\hbar$ is the reduced Planck constant, and $e$ is the elementary charge. The stochastic thermal field is expressed as [31-33]

$$\overrightarrow{H}_{th} = \vec{\eta}\sqrt{\frac{2\alpha k_B T}{\mu_0^2 M_s \gamma V \Delta t}} \tag{4}$$

where $k_{\mathrm{B}}$ is the Boltzmann constant, $T$ is the temperature, $\Delta t$ is the integration time step, and $\vec{\eta}$ is a random vector whose components are independently sampled from a standard normal distribution at each time step when thermal fluctuations are included.

Equation (2) can be rewritten in an explicit form as

$$\frac{d\overrightarrow{m}}{dt} = \frac{\gamma_0}{1+\alpha^2}\begin{bmatrix} -\overrightarrow{m}\times(\overrightarrow{H}_{eff}+\overrightarrow{H}_{th})+H_{DL}\overrightarrow{m}\times(\overrightarrow{m}\times\overrightarrow{\sigma}) \\ -\alpha\overrightarrow{m}\times(\overrightarrow{m}\times(\overrightarrow{H}_{eff}+\overrightarrow{H}_{th}))+H_{DL}\alpha\overrightarrow{m}\times(\overrightarrow{m}\times(\overrightarrow{m}\times\overrightarrow{\sigma})) \end{bmatrix} \tag{5}$$

The magnetization dynamics are obtained by numerically integrating Eq. (5) using the parameters listed in Table I. Each simulation proceeds in three sequential stages: (i) initial thermalization, (ii) current-driven dynamics, and (iii) post-pulse relaxation. In stage (i), the magnetization is initialized along the +z direction and allowed to reach thermal equilibrium in the absence of an applied current. In stage (ii), a current pulse is applied, driving the magnetization evolution under the action of SOT. In stage (iii), upon current removal, the magnetization relaxes toward either the +z or -z direction. Unless otherwise specified, thermal fluctuations are included during stages (i) and (iii) but neglected during stage (ii) to isolate the influence of the initial magnetization distribution on the current-driven dynamics. As will be shown later, thermal fluctuations during stage (ii) have a negligible effect on the switching probability under the conditions studied. Neglecting these fluctuations facilitates the analytical derivation and provides a clearer physical picture of how the initial magnetization distribution influences the switching probability.

**TABLE I Parameters used in the macrospin simulations unless otherwise specified.**

| Parameters | Quantity | Value |
| --- | --- | --- |
| Gilbert damping constant | $\alpha$ | 0.015 [34] |
| Saturation magnetization | $M_s$ | $1.1\times10^6$ A/m [35] |
| Anisotropy field | $\mu_0 H_k$ | 0.214 T [35] |
| Damping-like SOT efficiency | $\xi_{DL}$ | -0.3 [36] |
| FM thickness | $t_{FM}$ | 1 nm |
| FM diameter | $d_{FM}$ | 100 nm |
| Numerical integration time step | $\Delta t$ | 0.1 ps |
| Temperature | $T$ | 300 K |

**Results and Discussion**:

At a current density of $J = 0.95 \times 10^{12} A/m^2$, repeated numerical simulations reveal three representative dynamical trajectories of field-free SOT-induced probabilistic switching of perpendicular magnetization, as shown in Fig. 2. In Fig. 2(a), the magnetization evolves toward a stable point near the +z direction under the applied SOT and remains stationary there. After current removal, the magnetization relaxes back toward +z, without switching. In Figs. 2(b) and 2(c), the magnetization rapidly approaches the stable point along the +y direction and remains there during the current pulse. After current removal, the magnetization undergoes stochastic relaxation toward either the +z direction (without switching) or the -z direction (with switching). Based on these three representative trajectories, we next analyze the stability of the current-driven fixed points to further understand the underlying magnetization dynamics.

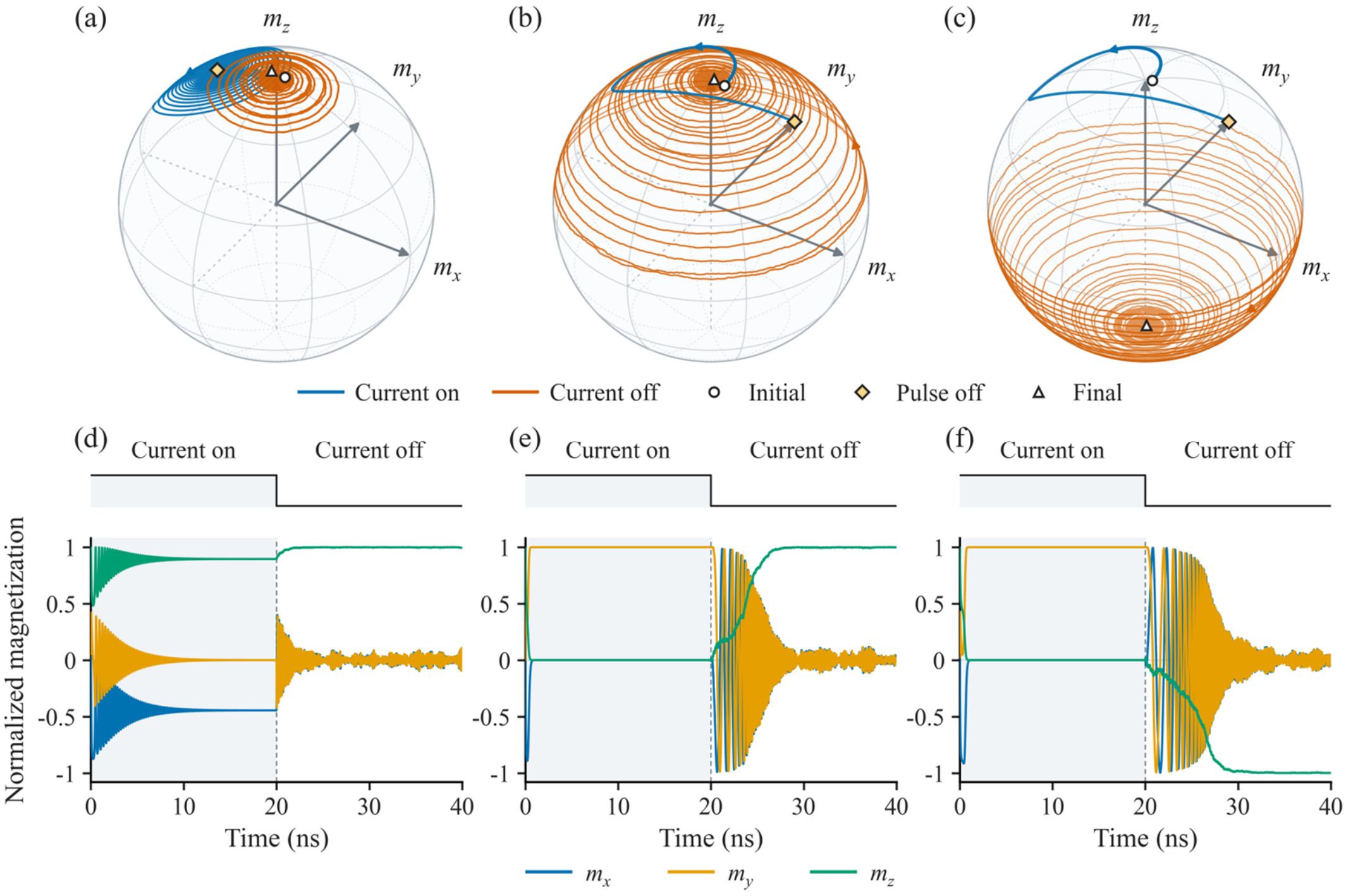

**FIG. 2. Representative magnetization trajectories of SOT-induced probabilistic switching of perpendicular magnetization at the same current density.** (a, d) The magnetization approaches

a stable state near +z during the current pulse and returns to +z during post-pulse relaxation. (b, e) The magnetization approaches the +y stable state during the current pulse and relaxes toward +z after current removal. (c, f) The magnetization approaches the +y stable state during the current pulse and relaxes toward −z after current removal.

Ignoring the effects of thermal fluctuations, the fixed points of the magnetization dynamics at the end of the current pulse satisfy $\frac{d\vec{m}}{dt} = 0$, and Eq. (2) can be simplified to

$$-\gamma_0 \vec{m} \times \vec{H}_{eff} + \gamma_0 H_{DL} \vec{m} \times (\vec{m} \times \vec{\sigma}) = 0 \tag{6}$$

Substituting the expressions for the effective field and the unit magnetization vector into Eq. (6) and expressing the result in spherical coordinates, we obtain

$$\left\{ \begin{array}{c} H_{DL} \cos\theta \sin\varphi = 0 \\ -H_k \sin\theta \cos\theta + H_{DL} \cos\varphi = 0 \end{array} \right. \tag{7}$$

Solving the above fixed-point equations yields six solutions: $(0, 1, 0)$, $(0, -1, 0)$, $(\sin\beta, 0, \cos\beta)$, $(\cos\beta, 0, \sin\beta)$, $(-\sin\beta, 0, -\cos\beta)$, $(-\cos\beta, 0, -\sin\beta)$, where $\beta = \frac{1}{2}\arcsin\frac{2H_{DL}}{H_k}$, $-1 < \frac{2H_{DL}}{H_k} < 0$, and $-\pi/4 < \beta < 0$. Among these six fixed points, two lie in the upper hemisphere, two in the lower hemisphere, and the remaining two lie along the y axis. Since the differences among the three representative dynamical trajectories primarily arise from the dynamics in the upper hemisphere, we focus on the stability of the two fixed points located in this hemisphere. For $H_{DL}<0$ and $H_k>0$, these two fixed points are given by $\vec{m}_A = (\sin\beta, 0, \cos\beta)$ and $\vec{m}_B = (-\cos\beta, 0, -\sin\beta)$. To determine the stability of each fixed point, we perform a linear stability analysis [37, 38]. Linearizing the equations of motion about each fixed point yields the following Jacobian matrix,

$$X = \frac{\gamma_0 H_k}{1+\alpha^2} \begin{pmatrix} -\alpha\cos 2\theta_0 & -\cos^2\theta_0 \\ \cos 2\theta_0 & -\alpha\cos^2\theta_0 \end{pmatrix} \tag{8}$$

where $\theta_0$ denotes the polar angle of the fixed point. The determinant and trace of this matrix are

$$\det(X) = \frac{(\gamma_0 H_k)^2}{1+\alpha^2} \cos 2\theta_0 \cos^2\theta_0 \tag{9}$$

$$tr(X) = -\frac{\alpha\gamma_0 H_k}{1+\alpha^2} (\cos 2\theta_0 + \cos^2\theta_0) \tag{10}$$

The corresponding eigenvalues are

$$\lambda = \frac{(tr(X)) \pm \sqrt{(tr(X))^2 - 4(\det(X))}}{2} \tag{11}$$

For the upper fixed point $\vec{m}_A = (\sin\beta, 0, \cos\beta)$, the corresponding polar angle is $\theta_0 = -\beta$, with $0 < \theta_0 < \pi/4$. Consequently, $\det(X) > 0$ and $\mathrm{tr}(X) < 0$, confirming that $\vec{m}_A$ is a stable point. For the lower fixed point in the upper hemisphere, $\vec{m}_B = (-\cos\beta, 0, -\sin\beta)$, the corresponding polar angle is $\theta_0 = \pi/2 + \beta$, with $\pi/4 < \theta_0 < \pi/2$. In this case, $\det(X) < 0$, indicating that $\vec{m}_B$ is a saddle point. Therefore, throughout the range $-1 < \frac{2H_{DL}}{H_k} < 0$, the higher fixed point in the upper hemisphere is a stable point, whereas the lower one remains a saddle point.

As the current density increases from zero, the $m_z$ component of the stable point gradually decreases from 1, whereas that of the saddle point increases from 0. The two fixed points approach each other and eventually merge when $\frac{2H_{DL}}{H_k} = -1$. Combining this condition with Eq. (3), we obtain the critical current density,

$$J_c = -\frac{e\mu_0 M_S t_{FM} H_k}{\hbar \xi_{DL}} = 1.1921 \times 10^{12}\ \mathrm{A \cdot m^{-2}} \tag{12}$$

Above this critical current density, no fixed points exist in the upper hemisphere.

Figure 3(a) shows the evolution of the stable (solid blue) and saddle (dashed orange) fixed-point branches as a function of the normalized current density $r = -\frac{2H_{DL}}{H_k} = \frac{J}{J_c}$. The shaded region indicates the absence of fixed points in the upper hemisphere. Figure 3(b) further illustrates the corresponding fixed-point trajectories in the $m_x$-$m_z$ plane. The two branches merge at the critical point $(-1/\sqrt{2}, 0, 1/\sqrt{2})$, where the stable point and the saddle point coalesce.

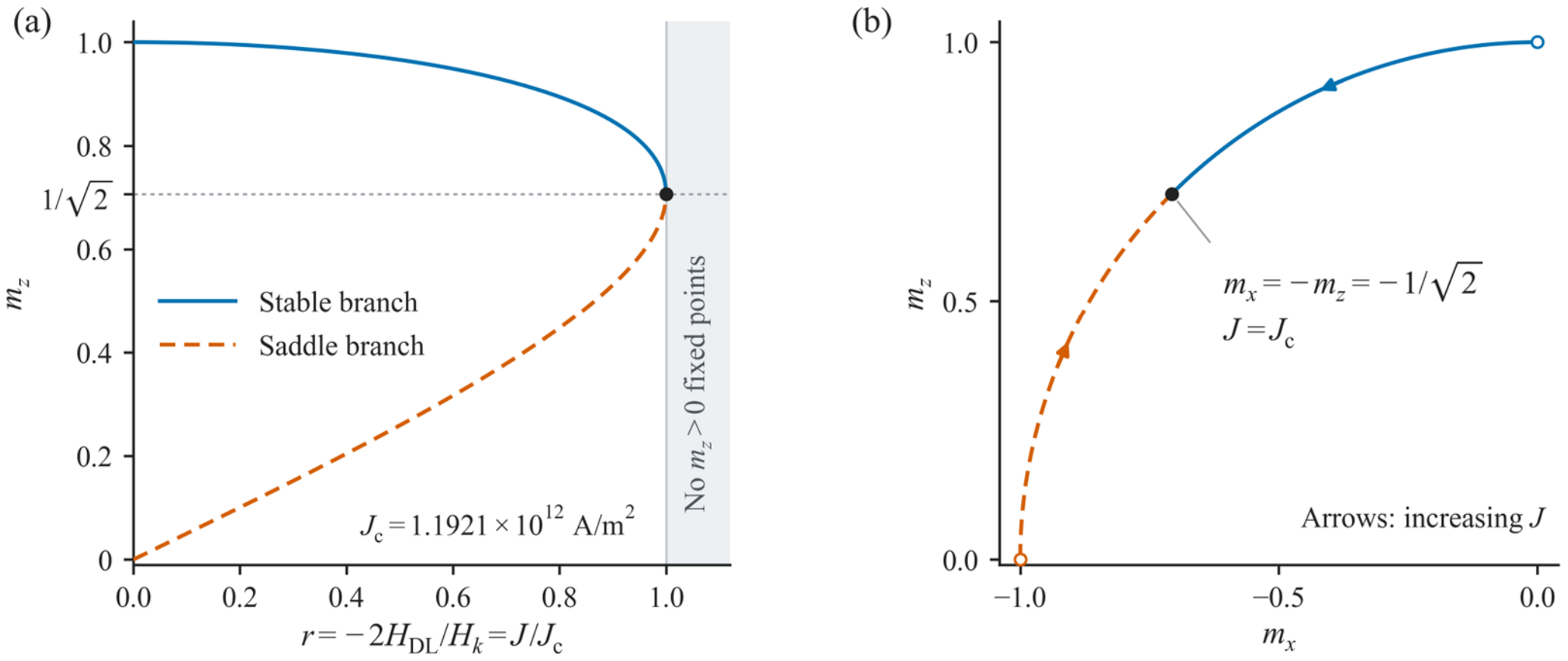

**FIG. 3. Evolution and stability of fixed points in the upper hemisphere.** (a) Current dependence of fixed-point positions. (b) Fixed-point trajectories in the $m_x$-$m_z$ plane.

Having identified the stable and saddle points, we next investigate the magnetization trajectories during the current pulse. Figure 4 shows representative magnetization trajectories together with the corresponding fixed points at $J = 0.95 \times 10^{12} A \cdot \mathrm{m}^{-2} \approx 0.80 J_c$.

The open circles represent the initial magnetization states obtained at the end of initial thermalization. The blue filled circles denote the stable point in the upper hemisphere, which is tilted slightly away from the +z direction and is hereafter denoted by $S_z$. The orange squares represent the in-plane stable point $S_y = (0, 1, 0)$, while the black diamonds indicate the saddle point $U$. Figures 4(a)–4(c) show the projections of the magnetization trajectories onto the $m_x$-$m_z$, $m_y$-$m_z$, and $m_x$-$m_y$ planes, respectively.

Upon current application, the magnetization evolves from its thermally initialized state and exhibits two distinct dynamical behaviors. For the first type of trajectory (blue), the magnetization undergoes damped precession around the tilted stable point $S_z$. The precession amplitude gradually decreases under the action of Gilbert damping, and the magnetization eventually converges to $S_z$. For the second type of trajectory (orange), the magnetization initially undergoes approximately half a precessional cycle around $S_z$, and then rapidly approaches the in-plane stable point $S_y$. A comparison of the two types of trajectories suggests that the selection of the current-driven stable state is primarily determined by the difference in their initial precessional dynamics. As further illustrated by the enlarged views near the saddle point $U$, the blue trajectories do not cross the saddle point. This observation suggests that the saddle point may play an important role in determining the current-driven dynamical outcome.

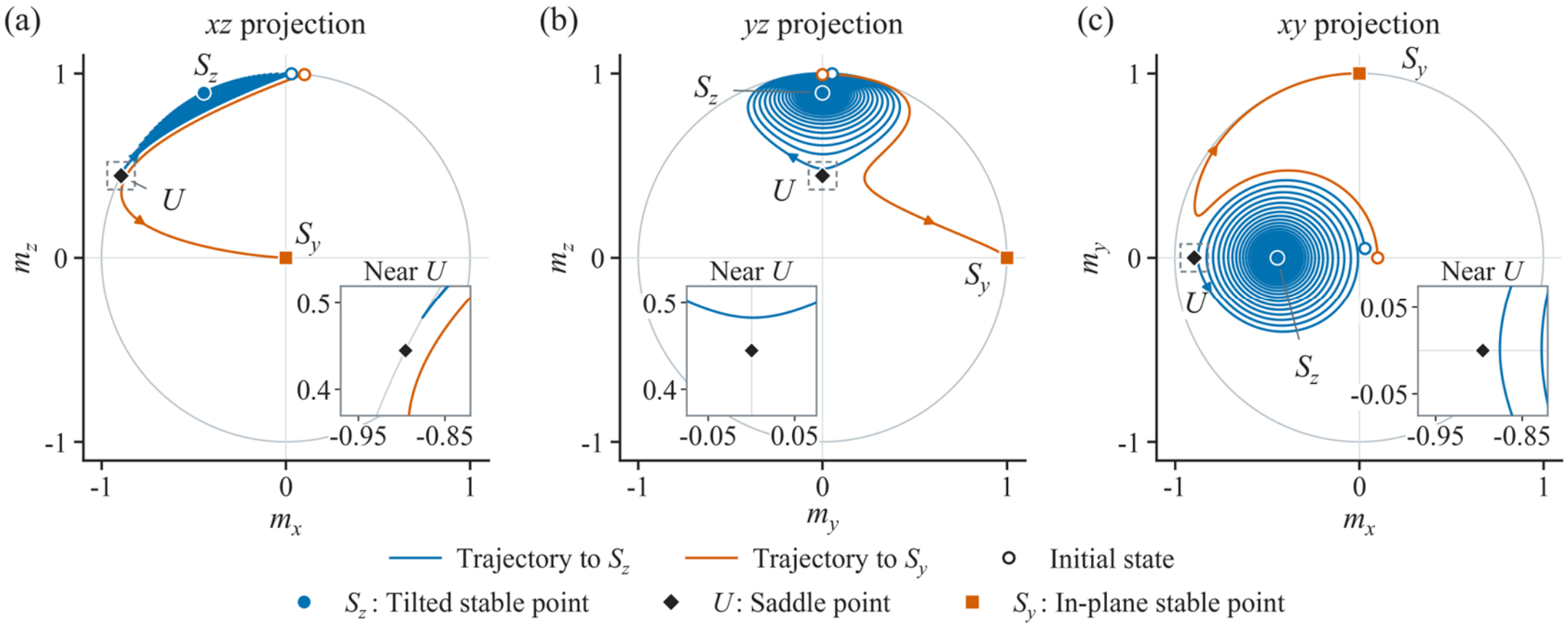

**FIG. 4. Magnetization dynamics trajectories and fixed points.** (a-c) correspond to projections onto the $m_x$-$m_z$, $m_y$-$m_z$, and $m_x$-$m_y$ planes, respectively. The inset is a zoomed-in view near the saddle point $U$.

In the absence of thermal fluctuations during the current pulse, the magnetization dynamics are deterministic. For a given current density, the magnetization trajectory during the pulse is therefore uniquely determined by the initial magnetization state. To understand the origin of the probabilistic switching transition, we next examine the distribution of initial magnetization states and their subsequent dynamical evolution. Owing to the perpendicular magnetic anisotropy, the thermally equilibrated Boltzmann distribution is concentrated near the +z direction, as schematically illustrated in Fig. 5(a).

To establish the relationship between the initial magnetization states and the switching outcomes, 1000 independent macrospin simulations are performed at each current density. The initial states are projected onto the $m_x$-$m_y$ plane and classified according to their current-driven attractors and post-pulse switching outcomes. In Fig. 5, blue circles denote initial states captured by $S_z$ without subsequent switching, while yellow triangles and red circles denote those captured by $S_y$ that subsequently relax toward +z and −z, respectively.

Figures 5(b)–5(f) show the initial-state distributions corresponding to switching probabilities of 0.0%, 13.5%, 24.9%, 35.8%, and 50.3%, respectively. As the current density increases, the boundary separating the basins of attraction of $S_z$ and $S_y$ shifts systematically, resulting in an increasing fraction of initial states captured by $S_y$. When the switching probability approaches 50%, nearly all initial states are captured by $S_y$. Furthermore, the comparable numbers of interspersed yellow and red markers indicate that the magnetization captured by $S_y$ relaxes toward +z and −z with approximately equal probabilities after current removal.

These observations reveal that the probability transition originates from the redistribution of thermally distributed initial magnetization states between the two current-driven basins of attraction as the current density increases. Since the states captured by $S_z$ remain unswitched, whereas those captured by $S_y$ switch with approximately 50% probability, the final switching probability can be expressed as

$$P_{sw} = \frac{1}{2} P_{+y} \tag{13}$$

where $P_{+y}$ denotes the probability of the magnetization being captured by $S_y$ at the end of the current pulse. This relation establishes a quantitative connection between the current-driven magnetization dynamics and the final switching probability.

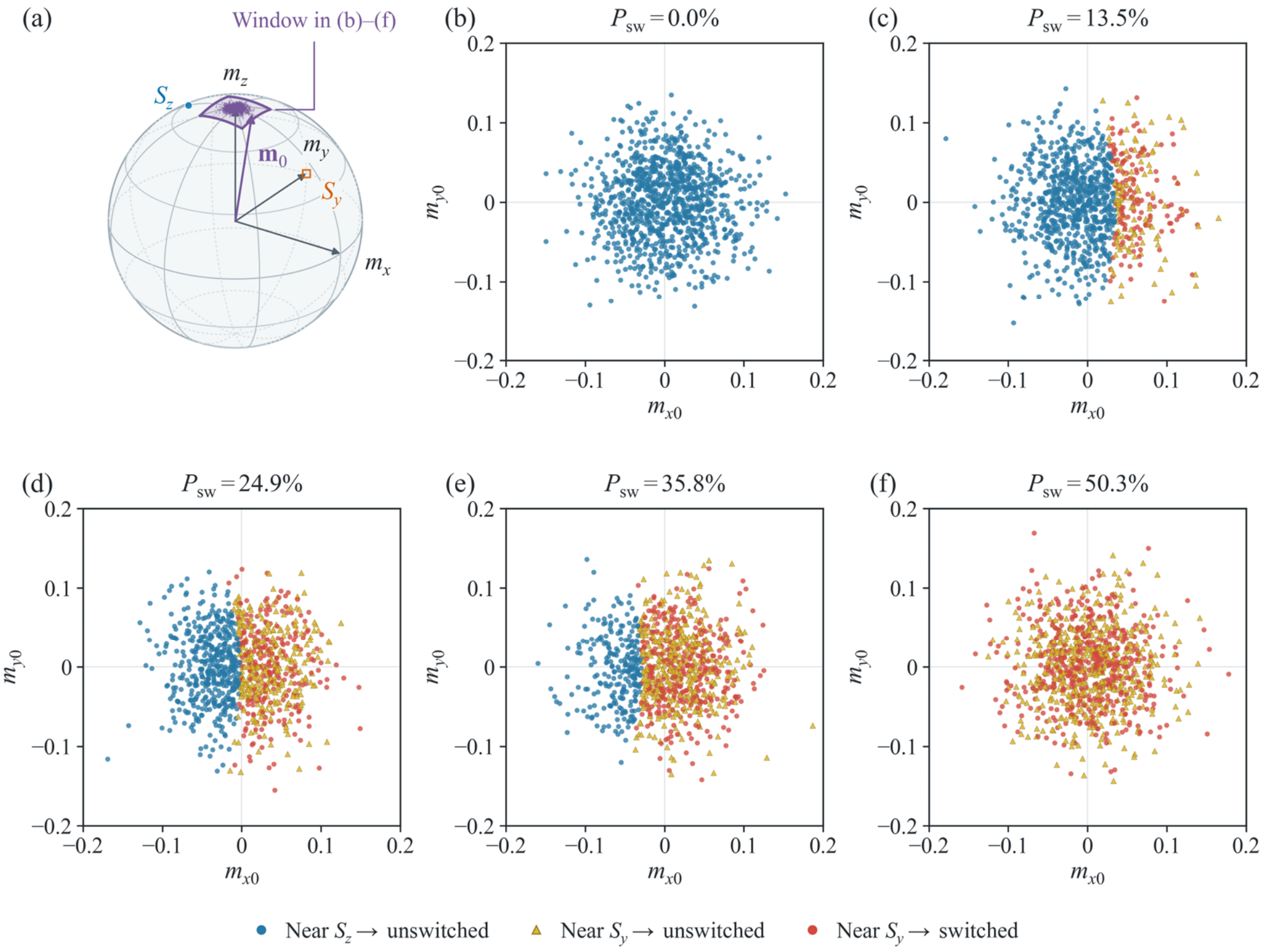

**FIG. 5. Distribution of initial magnetization states and their dynamical outcomes.** (a) Schematic illustration of the initial magnetization distribution at the end of initial thermalization. (b–f) Classification of initial magnetization states corresponding to switching probabilities of 0%, 13.5%, 24.9%, 35.8%, and 50.3%, respectively. Blue circles denote states captured by $S_z$ without subsequent switching. Yellow triangles and red circles denote states captured by $S_y$ that subsequently relax toward +z (without switching) and −z (with switching), respectively.

The magnetization trajectories discussed above suggest that the saddle point $U$ plays a crucial role in separating distinct dynamical outcomes. We therefore hypothesize that the boundary between the basins of attraction of $S_z$ and $S_y$ corresponds to the stable manifold of $U$, which consists of magnetization states whose trajectories approach the saddle point under forward-time evolution. To examine this hypothesis, we reconstruct the stable manifold by backward integration [39] of the deterministic LLG equation.

During the current pulse, the magnetization dynamics can be expressed as

$$\frac{d\overrightarrow{m}}{dt} = f\left(\overrightarrow{m}\right) \tag{14}$$

Introducing the reversed time variable $\tau = -t$ yields

$$\frac{d\overrightarrow{m}}{d\tau} = -f\left(\overrightarrow{m}\right) \tag{15}$$

Since $f(\overrightarrow{m}) = 0$ at the saddle point, backward integration must be initiated from a slightly perturbed state. The Jacobian matrix $X$ evaluated at $U$ has two real eigenvalues satisfying $\lambda_{\mathrm{s}} < 0$ and $\lambda_{\mathrm{u}} > 0$, where the subscripts s and u denote the stable and unstable modes, respectively. The stable eigendirection is determined by

$$\lambda_s \begin{pmatrix} u_s \\ v_s \end{pmatrix} = X \begin{pmatrix} u_s \\ v_s \end{pmatrix} \tag{16}$$

where $u_{\mathrm{s}}$ and $v_{\mathrm{s}}$ are the eigenvector components in the local orthonormal tangent basis at $U$. Transforming this eigenvector into a normalized three-dimensional vector $Y$, we define two perturbed initial states as

$$\overrightarrow{m}_{0,\pm} = \frac{\overrightarrow{m}_B \pm \varepsilon \overrightarrow{Y}}{\left|\overrightarrow{m}_B \pm \varepsilon \overrightarrow{Y}\right|} \tag{17}$$

where $\overrightarrow{m}_B$ is the saddle-point coordinate and $\varepsilon$ is a small perturbation magnitude.

Under backward-time evolution, the stable mode becomes unstable, allowing the two branches of the stable manifold to be numerically reconstructed. Since only one branch intersects the region occupied by the thermally distributed initial magnetization states, we focus exclusively on this branch in the following analysis. Figure 6(a) shows the corresponding trajectory. The enlarged view in Fig. 6(b) reveals that this branch closely follows the boundary separating the initial states captured by $S_z$ and $S_y$, identifying the saddle-point stable manifold as the boundary between the two basins of attraction.

Specifically, initial states on the left side of the boundary converge to $S_z$ without subsequent switching, whereas those on the right side converge to $S_y$ and subsequently switch with approximately 50% probability. Initial states lying exactly on the stable manifold asymptotically approach the saddle point. Their contribution to the switching probability is negligible because the stable manifold has zero measure with respect to the initial-state distribution. Consequently, integrating the initial-state probability density over the basin of attraction of $S_y$ yields $P_{+y}$. The switching probability can then be obtained from Eq. (13).

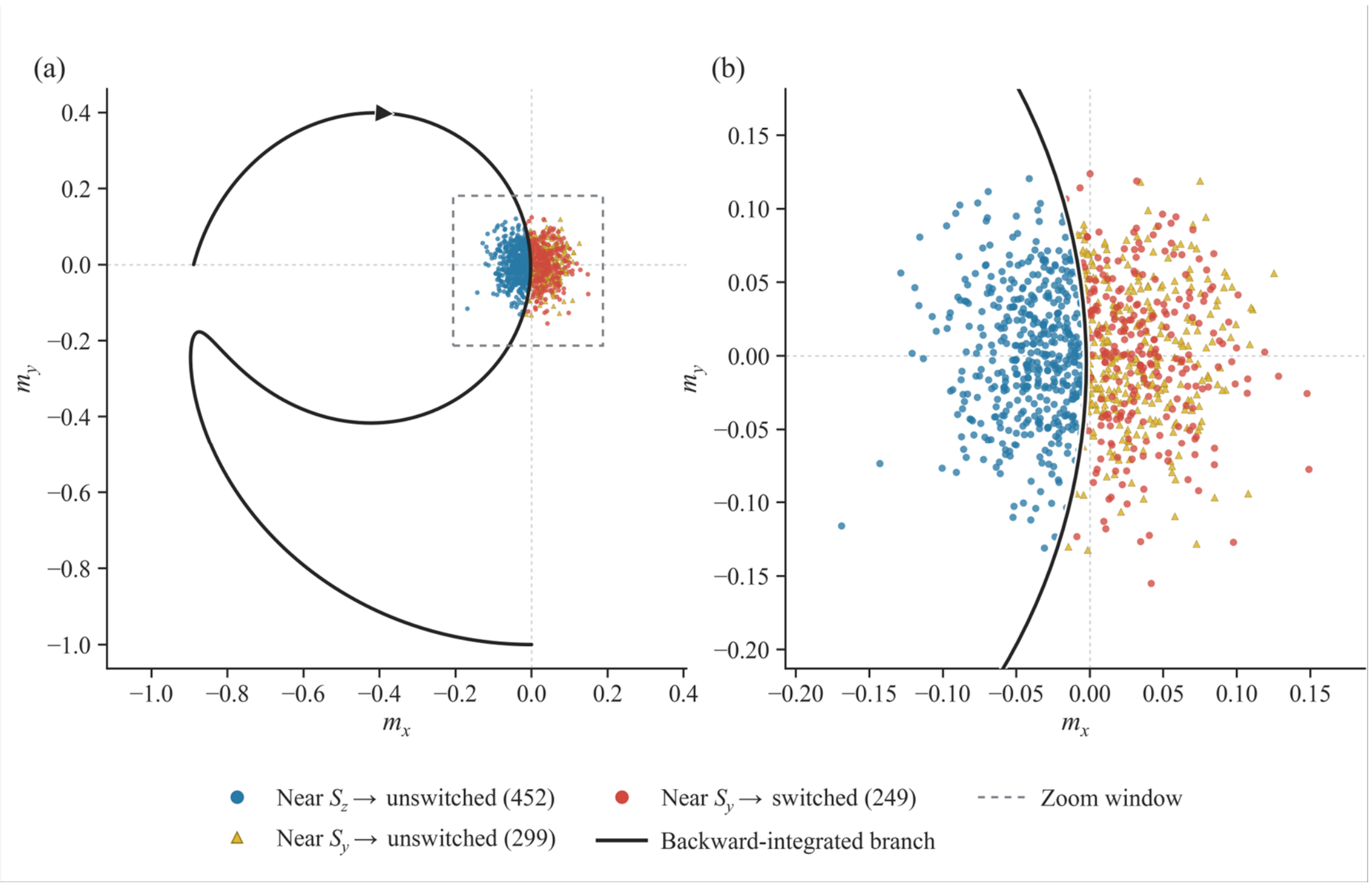

**FIG. 6. Initial magnetization state boundary based on saddle point backward integration.** (a) Saddle point backward integration trajectory. (b) Distribution of initial magnetization states relative to the boundary.

Although the dynamical boundary can be reconstructed by backward integration from the saddle point along its stable eigendirection, this numerical approach does not provide an explicit analytical relationship between the switching probability and the current density. In the weak-damping limit, neglecting Gilbert damping simplifies the LLG equation, allowing an approximate analytical determination of the dynamical boundary. By combining this boundary with the thermal equilibrium distribution of the initial magnetization states, we derive an analytical model for the switching probability as a function of current density and validate it against numerical simulations.

In the weak-damping limit, neglecting the Gilbert damping term in the LLG equation yields the following equations in Cartesian coordinates:

$$\frac{dm_x}{dt} = \gamma_0 \left( -H_k m_y m_z + H_{DL} m_x m_y \right) \tag{18}$$

$$\frac{dm_y}{dt} = \gamma_0 \left[ H_k m_x m_z - H_{DL} \left( 1 - m_y^2 \right) \right] \tag{19}$$

$$\frac{dm_z}{dt} = \gamma_0 H_{DL} m_y m_z \tag{20}$$

For magnetization trajectories in the upper hemisphere ($m_z > 0$), these equations give

$$\frac{d}{dt}\left(\frac{m_x}{m_z}\right) = -\gamma_0 H_k m_y \tag{21}$$

and

$$\frac{d}{dt}\ln m_z = \gamma_0 H_{DL} m_y \tag{22}$$

Under a constant applied current, both $H_{DL}$ and $H_k$ are time-independent. Eliminating $m_y$ from the above two equations yields

$$\frac{d}{dt}\left(H_{DL}\frac{m_x}{m_z} + H_k \ln m_z\right) = 0 \tag{23}$$

Consequently, in the absence of Gilbert damping, the magnetization dynamics in the upper hemisphere obey the following conservation relation:

$$H_{DL}\frac{m_x}{m_z} + H_k \ln m_z = C \tag{24}$$

where $C$ is a constant determined by the initial magnetization state for given values of $H_{DL}$ and $H_k$.

Although the conservation relation provides an implicit description of the magnetization trajectories, further approximations are required to obtain an explicit analytical expression for the dynamical boundary. Since the thermally distributed initial magnetization states are concentrated near the +z direction, and the numerically reconstructed boundary is nearly vertical in this region, the boundary in the $m_x$-$m_y$ plane is approximated as

$$x = m_{x_0,c} \tag{25}$$

where $m_{x_0,c}$ denotes the $x$-component of the intersection between the dynamical boundary and the $m_y = 0$ plane.

For a given current density, the saddle point in the upper hemisphere is given by

$$\overrightarrow{m}_B = (-\cos\beta, 0, -\sin\beta) = (m_{x,s}, 0, m_{z,s}) \tag{26}$$

In the zero-damping approximation, the critical trajectory and the saddle point share the same conserved quantity. Using the normalization condition $m_{z_0,c} = \sqrt{1 - m_{x_0,c}^2}$, we obtain

$$H_{DL} m_{x_0,c} (1 - m_{x_0,c}^2)^{-\frac{1}{2}} + \frac{H_k}{2}\ln(1 - m_{x_0,c}^2) = H_{DL}\frac{m_{x,s}}{m_{z,s}} + H_k \ln m_{z,s} \tag{27}$$

Expanding the left-hand side around $m_{x_0,c} = 0$ to the second order through Taylor expansion yields

$$\frac{H_k}{2} m_{x_0,c}^2 - H_{DL} m_{x_0,c} + H_{DL} \frac{m_{x,s}}{m_{z,s}} + H_k \ln m_{z,s} = 0 \tag{28}$$

Using the fixed-point condition $H_{DL} = H_k m_{x,s} m_{z,s}$ and the normalization condition $m_{x,s}^2 + m_{z,s}^2 = 1$, and selecting the root closer to zero for $H_{DL} < 0$, we obtain

$$m_{x_0,c} = \frac{H_{DL} + \sqrt{H_{DL}^2 - 2H_k^2(1 - m_{z,s}^2 + \ln m_{z,s})}}{H_k} \tag{29}$$

Since both $H_{DL}$ and $m_{z,s}$ are functions of the current density $J$, this expression establishes an approximate analytical relationship between the position of the dynamical boundary and the applied current density.

Having analytically determined the position of the dynamical boundary, we now derive the switching probability by considering the thermal equilibrium distribution of the initial magnetization states. During initial thermalization, the magnetization reaches thermal equilibrium near the +z easy-axis direction. The equilibrium probability distribution restricted to the upper hemisphere follows the Boltzmann distribution [40, 41],

$$dP = \frac{1}{Z} \exp(-\frac{E}{k_B T}) d\Omega \tag{30}$$

where $E$ is the magnetic free energy, $Z$ is the partition function for normalization, and $\mathrm{d}\Omega$ is the surface area element of the unit sphere. In the absence of an applied magnetic field and applied current, the magnetic free energy is given by

$$E = -K_{eff} V m_z^2 = K_{eff} V (m_x^2 + m_y^2) - K_{eff} V \tag{31}$$

where $K_{eff} = \frac{1}{2} \mu_0 M_s H_k$ is the effective perpendicular magnetic anisotropy energy density and $V$ is the volume of the ferromagnetic layer. Absorbing the magnetization-independent energy term into the normalization constant and introducing the thermal stability factor $\Delta = {VK_{eff}}/{k_B T}$, the probability distribution becomes

$$dP = \frac{1}{Z} \exp\left[-\Delta(m_x^2 + m_y^2)\right] d\Omega \tag{32}$$

To facilitate probability integration over the dynamical basin of attraction, the distribution is projected onto the $m_x$-$m_y$ plane. Using $m_z = \sqrt{1 - m_x^2 - m_y^2}$, the surface area element in the upper hemisphere is expressed as

$$d\Omega = \sqrt{1+\left(\frac{\partial m_z}{\partial m_x}\right)^2+\left(\frac{\partial m_z}{\partial m_y}\right)^2}\, dm_x dm_y = \frac{1}{\sqrt{1-m_x^2-m_y^2}}\, dm_x dm_y \tag{33}$$

The corresponding probability distribution is therefore

$$dP = \frac{1}{Z}\frac{\exp\left[-\Delta(m_x^2+m_y^2)\right]}{\sqrt{1-m_x^2-m_y^2}}\, dm_x dm_y \tag{34}$$

For a sufficiently large thermal stability factor, the initial magnetization states are strongly concentrated near the +z direction, such that

$$\frac{1}{\sqrt{1-m_x^2-m_y^2}} \approx 1 \tag{35}$$

And the normalization integral can be extended to the entire $m_x$-$m_y$ plane. The resulting probability density takes the form of a two-dimensional Gaussian distribution,

$$p(m_x, m_y) = \frac{\Delta}{\pi}\exp\left[-\Delta(m_x^2+m_y^2)\right] \tag{36}$$

Accordingly, $m_x$ and $m_y$ are approximately independent Gaussian variables with zero mean and identical variance, $\sigma^2 = \frac{1}{2\Delta} = \frac{k_B T}{2VK_{eff}}$.

Combining this distribution with the analytical boundary derived in Eq. (29), the probability of the magnetization reaching the in-plane stable point along +$y$ at the end of the current pulse is obtained by integrating the probability density over the region $x > m_{x_0,c}$,

$$\begin{aligned}
P_{+y} &= \int_{m_{\mathrm{x}0,c}}^{+\infty}\int_{-\infty}^{+\infty} p(m_x, m_y)\, dm_y dm_x \\
&= \frac{1}{\sqrt{2\pi}\sigma}\int_{m_{\mathrm{x}0,c}}^{+\infty} \exp\left[-\frac{(m_x^2)}{2\sigma^2}\right] dm_x \\
&= \frac{1}{2}\mathrm{erfc}(m_{\mathrm{x}0,c}\sqrt{\Delta})
\end{aligned} \tag{37}$$

where erfc(·) is the complementary error function.

As discussed above, magnetization states captured by the in-plane stable point relax toward the +z and −z directions with approximately equal probabilities after current removal. The final switching probability is therefore given by

$$P_{sw} = \frac{1}{2}P_{+y} = \frac{1}{4}\mathrm{erfc}(m_{\mathrm{x}0,c}\sqrt{\Delta}) \tag{38}$$

Since $m_{x_0,c}$ depends on the current density $J$, this expression establishes an analytical relationship between the switching probability and the applied current density in the weak-damping limit.

To evaluate the accuracy and applicability of the analytical model, macrospin simulations were performed for Gilbert damping constants of 0.001, 0.005, 0.01, 0.015, 0.05, and 0.1, with 1000 independent realizations at each current density. The resulting $P_{+y}$–$J$ and $P_{sw}$–$J$ relations are compared with the analytical predictions in Fig. 7. At sufficiently high current densities, both the analytical and numerical results yield a saturation value of 100% for $P_{+y}$, while the simulated switching probability fluctuates around the theoretical value of 50%. This behavior is consistent with the relation $P_{sw} = \frac{1}{2} P_{+y}$, reflecting the nearly equal probabilities of relaxation toward +z and −z after current removal once the magnetization reaches the in-plane stable point. Moreover, as the Gilbert damping constant decreases from 0.1 to 0.001, the simulated probability curves progressively approach the analytical predictions, supporting the validity of the proposed model in the weak-damping regime.

To further quantify the influence of Gilbert damping on the probability transition, weighted isotonic regression [42] and linear interpolation were employed to extract the characteristic position and width of the transition region. For each Gilbert damping constant, the simulated $P_{+y}$ data were arranged in ascending order of current density and subjected to isotonic regression, with the number of realizations at each current density used as the weight. This procedure enforces a monotonically nondecreasing probability dependence while suppressing statistical fluctuations arising from finite sampling.

The current densities corresponding to $P_{+y}$ = 10%, 50%, and 90%, denoted by $J_{10}$, $J_{50}$, and $J_{90}$, respectively, were subsequently extracted from the regression results by linear interpolation. The position and width of the transition region were characterized by $J_{50}$ and $J_{90} - J_{10}$, respectively.

An analytical expression for the transition position $J_{50}$ can be further derived in the weak-damping limit. According to Eq. (37), $P_{+y}$=50% corresponds to $m_{x0,c} = 0$, indicating that the approximate basin boundary passes through the center of the initial magnetization distribution. Substituting $m_{x0,c} = 0$ into Eq. (27) and using the saddle-point condition $H_{DL} = H_k m_{x,s} m_{z,s}$ and the normalization condition, we obtain

$$1 - m_{z,s}^2 + \ln m_{z,s} = 0 \tag{39}$$

Within the saddle point range $0 < m_{z,s} < 1/\sqrt{2}$, Eq. (39) has a unique solution of $m_{z,s} \approx 0.45076$, which gives $H_{DL,50}/H_k \approx -0.40237$. The transition position is therefore given by

$$J_{50} \approx -0.80474 \frac{e\mu_0 M_S t_{FM} H_k}{\hbar \xi_{DL}} = 0.80474 J_c \tag{40}$$

This result shows that the midpoint of the probability transition is reached at approximately 80.5% of the critical current density at which the tilted stable point and the saddle point coalesce. At $J = J_{50}$, the two fixed points still coexist, highlighting the role of the current-induced basin boundary displacement in probabilistic switching.

Figure 7(c, d) compares the transition position and width obtained from numerical simulations with the analytical predictions as functions of the Gilbert damping constant. Both the transition position and width are normalized by the critical current density $J_c$. The dashed lines represent the analytical predictions, while the symbols represent the numerical results. As the Gilbert damping constant decreases, the transition position progressively approaches the analytical prediction, and the transition width generally exhibits a similar trend. The agreement in both quantities provides evidence for the validity of the model in the weak-damping regime.

In particular, a Gilbert damping constant of approximately 0.015 has been reported for perpendicularly magnetized W/CoFeB/MgO films [34]. At $\alpha = 0.015$, the simulated transition position and width deviate from the corresponding analytical predictions by only 0.95% and 0.87%, respectively. These results further support the utility of the analytical model for predicting the transition position and width in perpendicularly magnetized CoFeB-based systems.

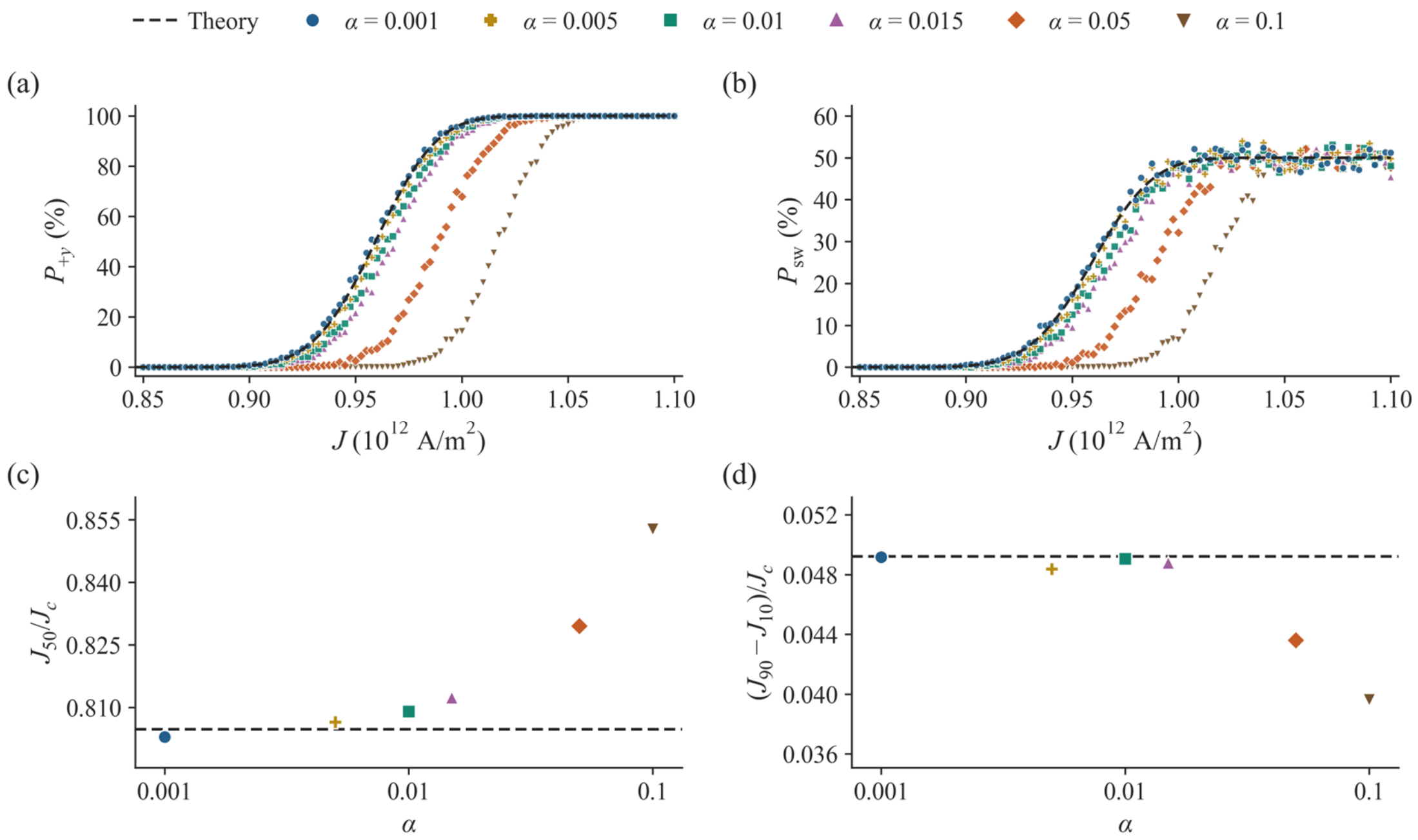

**FIG. 7. Comparison of analytical and numerical results for the switching probability transition at different Gilbert damping constants.** (a) $P_{+y}$ and (b) $P_{sw}$ as functions of current density $J$. (c) Normalized transition position, $J_{50}/J_c$, and (d) normalized transition width, $(J_{90} - J_{10})/J_c$, as functions of the Gilbert damping constant $\alpha$. Here, $J_c$ denotes the critical current density defined in Eq. (12). The black dashed lines represent the analytical predictions in the weak-damping limit, while the colored symbols denote the numerical simulation results.

In the preceding analysis, thermal fluctuations during the current pulse were neglected. To assess the validity of this approximation, we compare the magnetization dynamics and switching probabilities obtained with and without these fluctuations. Thermal fluctuations are retained during initial thermalization and post-pulse relaxation in both cases. Using the parameters listed in Table I, 1000 independent macrospin simulations were performed at a current density of $J = 0.97 \times 10^{12}$ $A/m^2 \approx 0.813J_c$ , both with and without thermal fluctuations during the current pulse. As shown in Fig. 8(a) and 8(d), in the absence of these fluctuations, the initial states evolving toward the stable points $S_z$ and $S_y$ are separated by a distinct boundary. When thermal fluctuations are included, the dynamical outcomes of some initial states change, leading to a mixing of the two populations near the original boundary. Nevertheless, the switching probability changes only slightly, from 28.6% to 29.5%. This weak dependence can be attributed to the partial compensation between noise-induced transitions from the $S_z$ outcome to the $S_y$ outcome and those in the opposite direction.

To further quantify this effect, 1000 independent simulations were performed at each current density for Gilbert damping constants of 0.001 and 0.015, both with and without thermal fluctuations during the current pulse. Figure 8 shows that, for each Gilbert damping constant, the resulting $P_{+y}$–$J$ and $P_{sw}$–$J$ relations obtained with and without thermal fluctuations during the current pulse nearly overlap. Furthermore, for $\alpha = 0.001$, the results obtained with thermal fluctuations remain in good agreement with the analytical predictions. These results indicate that, although thermal fluctuations during the current pulse alter individual magnetization trajectories, their influence on the overall switching probability is minor, further supporting the applicability of the analytical model in the weak-damping regime.

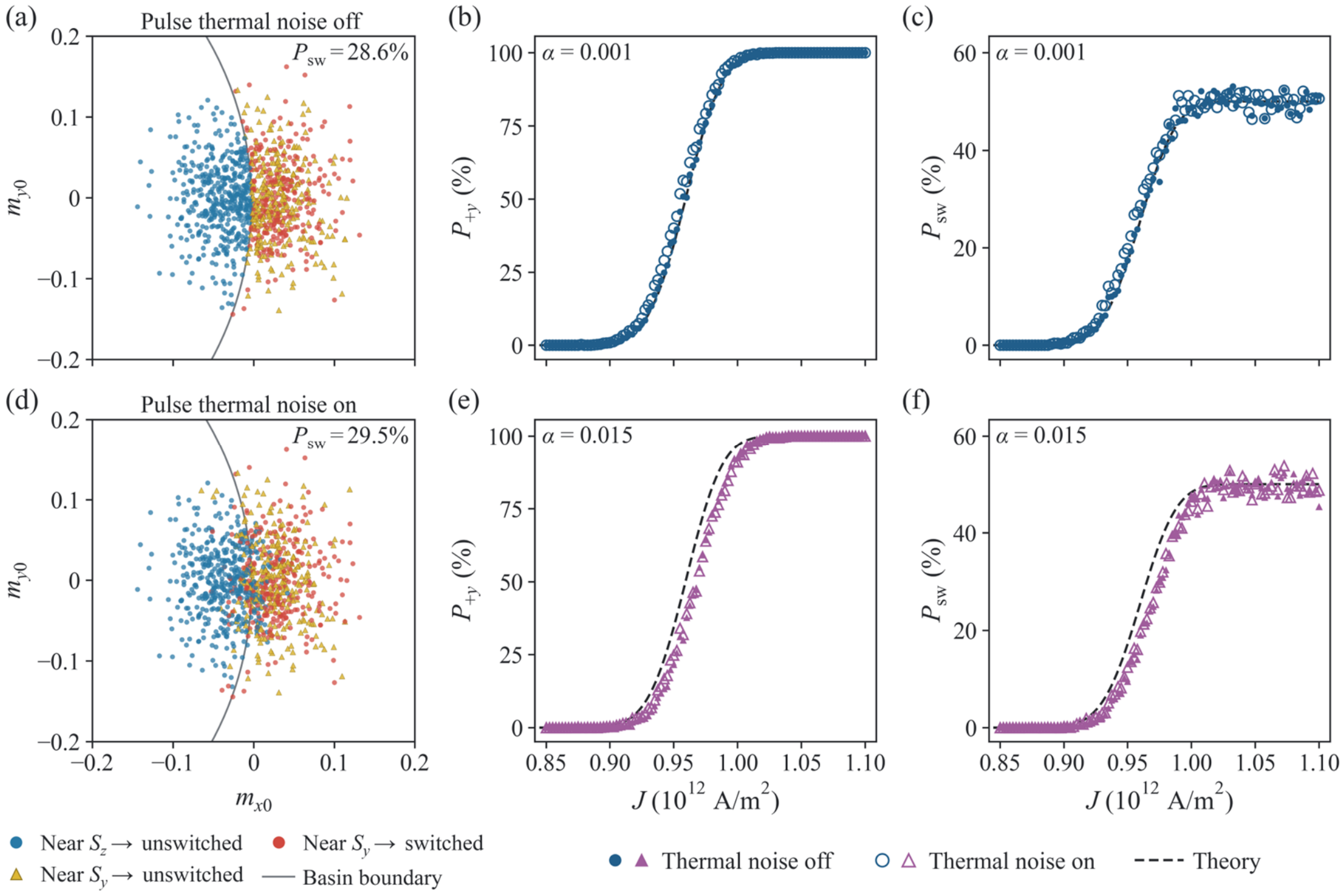

**FIG. 8. Effect of thermal fluctuations during the current pulse on magnetization dynamics and switching probability.** (a, d) Classification of initial magnetization states according to their dynamical outcomes without and with thermal fluctuations during the current pulse, respectively, at $\alpha = 0.015$ and $J = 0.97 \times 10^{12}$ A/m$^2$. The solid gray curves indicate the basin boundary. (b, e) $P_{+y,}$ and (c, f) $P_{sw}$ as a function of current density. The Gilbert damping constants are $\alpha = 0.001$ for (b, c) and $\alpha = 0.015$ for (e, f). In these four panels, filled and open symbols represent simulation results without and with thermal fluctuations during the current pulse, respectively. Black dashed lines denote the analytical predictions in the weak-damping limit.

## Conclusions:

In this work, we investigated the SOT-driven probabilistic switching of perpendicular magnetization at zero applied magnetic field, focusing on the transition region from 0% to 50% switching probability. Macrospin simulations and fixed-point stability analyses revealed that thermally distributed initial magnetization states evolve toward either a tilted stable point near +z or an in-plane stable point along +y during the current pulse. Through backward integration, we demonstrated that the boundary separating the two basins of attraction corresponds to the stable manifold of a saddle point. The shift of this boundary with increasing current density governs the probability transition. In the weak-damping limit, we identified a conserved quantity of the magnetization dynamics and derived an approximate analytical expression for the dynamical boundary using the saddle-point coordinates. By integrating the thermal equilibrium distribution of the initial magnetization states over the corresponding basin of attraction, we established an analytical model relating the switching probability to the current density. The analytical predictions agree well with macrospin simulation results in the weak-damping regime. In addition, while thermal noise during the current pulse perturbs individual magnetization trajectories, its net impact on the overall switching probability remains minimal. The close agreement between our analytical predictions and full stochastic simulations confirms the robustness of the model under realistic thermal conditions. Overall, these findings bridge initial thermal distributions and deterministic basin-boundary dynamics, offering a quantitative framework for tailoring probabilistic SOT switching in perpendicularly magnetized systems at zero applied magnetic field.

**Acknowledgements**: This work was supported by the National Key Research and Development Program of China (MOST) (Grant No. 2022YFA1402800), Beijing Natural Science Foundation (L2608013), the National Natural Science Foundation of China (NSFC) (Grant No. T2495210, T2495213, W2412079, and 12374131) and the Chinese Academy of Sciences President's International Fellowship Initiative (PIFI Grant No. 2025PG0006).